\documentclass[aps,prl,amsmath,nofootinbib,longbibliography,amssymb,twocolumn,10pt]{revtex4-2}

\usepackage[english]{babel}
\usepackage{graphicx}
\usepackage[normalem]{ulem}
\usepackage{soul}
\usepackage{float}
\usepackage[svgnames]{xcolor}
\usepackage{comment}
\usepackage[colorlinks, linkcolor=NavyBlue , citecolor= NavyBlue,urlcolor = NavyBlue, breaklinks=true]{hyperref}
\usepackage{verbatim}
\usepackage{mathtools}
\usepackage{esint}
\usepackage{marginnote}
\usepackage{amsmath}
\usepackage{enumitem}
\usepackage{bbold}

\newtheorem{theorem}{Theorem}
\newtheorem{lemma}{Lemma}
\newcommand{\defeq}{\vcentcolon=}

\begin{document}

\title{Girvin-MacDonald-Platzman Algebras in Multiband Systems}
\author{Peleg Emanuel}
\affiliation{Department of Condensed Matter Physics, Weizmann Institute of Science, Rehovot 76100, Israel}

\date{\today}

\begin{abstract}
Wang and Simon [Phys. Rev. Lett. 134, 136502 (2025)] proved that if the commutation algebra of single-band projected density operators closes, then it must be Girvin-MacDonald-Platzman (GMP). We extend the theorem to the multiband case. 
Moreover, we show that a projected density operator representation respecting lattice-translation symmetry is irreducible if and only if the number of bands $n$ and the total Chern number $C_{\text{tot}}$ are coprime, and that every GMP algebra has a unique such irreducible representation.
If $n \mid C_{\text{tot}}$, the density operators decompose into single-band operators, providing a trivial implementation of a multiband GMP algebra.
The $n \nmid C_{\text{tot}}$ case can be realized by folded Landau levels, suggesting a GMP limit of a recently proposed class of inherently multiband fractional Chern insulators.
In addition, we consider alternative algebras that close element-wise and show that they closely resemble the GMP algebra and, for nonzero Berry curvature, arise only for Landau-level multiplets.
\end{abstract}
\maketitle

\emph{Introduction.} 
Quantum geometry has long been believed to play a crucial role in the stabilization of fractional Chern insulators (FCIs)~\cite{canoIdealQuantumGeometry2026, liuRecentDevelopmentsFractional2024}.
The connection was established in a seminal work by Roy~\cite{royBandGeometryFractional2014, parameswaranFractionalChernInsulators2012}, which found that if the Fubini-Study metric of a band $g_{\boldsymbol{k}}$~\cite{provostRiemannianStructureManifolds1980, chengQuantumGeometricTensor2013, vermaQuantumGeometryHidden2026, yuQuantumGeometryQuantum2025} satisfies the ``trace condition'' ($\text{Tr} g_{\boldsymbol{k}} = |\Omega_{\boldsymbol{k}}|$) and the Berry curvature $\Omega_{\boldsymbol{k}}$ is constant, the density operators projected to the band satisfy the Girvin-MacDonald-Platzman (GMP) algebra~\cite{girvinCollectiveExcitationGapFractional1985, girvinMagnetorotonTheoryCollective1986} (see Eq.~\eqref{eq: GMP structure constants} below), the same algebra they obey in the lowest Landau level (LLL). Under these conditions, a flat band may be mapped onto the LLL, the traditional setting of the fractional quantum Hall effect, making it a promising candidate for hosting an FCI.

Our understanding of the role of quantum geometry has since expanded greatly, and now extends far beyond Landau-level mimicry. The geometric stability hypothesis~\cite{jacksonGeometricStabilityTopological2015}, suggesting that minimizing deviations from the trace condition and from a uniform Berry curvature helps stabilize FCIs, is supported numerically by many theoretical studies~\cite{jacksonGeometricStabilityTopological2015, parkerFieldtunedZerofieldFractional2026, morales-duranPressureenhancedFractionalChern2023, shiEffectsBerryCurvature2026, andrewsStabilityFractionalChern2024, emanuelUnifyingFrameworkFractional2025}, even far from saturating the trace inequality ($\text{Tr} g_{\boldsymbol{k}} \ge |\Omega_{\boldsymbol{k}}|$) or in the absence of an LLL limit~\cite{andrewsStabilityFractionalChern2024, shavitQuantumGeometryStabilization2024, emanuelUnifyingFrameworkFractional2025, emanuelCollectiveModesFractional2026}.
Bands satisfying the trace condition, often referred to as ``ideal'', may be mapped onto Landau levels (LLs) in curved space or with modified interactions~\cite{claassenPositionMomentumDualityFractional2015, wangExactLandauLevel2021, estienneIdealChernBands2023, wangOriginModelFractional2023}. 
Vortexability~\cite{ledwithVortexabilityUnifyingCriterion2023} extends the notion of ideal bands to a wider family in which the Laughlin wavefunction is a likely ground state~\cite{laughlinAnomalousQuantumHall1983, ledwithStrongCouplingTheory2021}.

Thus far, FCIs have been identified experimentally in tMoTe$_2$~\cite{zengThermodynamicEvidenceFractional2023, parkObservationFractionallyQuantized2023, caiSignaturesFractionalQuantum2023}
and pentalayer rhombohedral graphene~\cite{luFractionalQuantumAnomalous2024, luExtendedQuantumAnomalous2025, butler13Fractional2026}. The relevant bands of tMoTe$_2$ are adiabatically connected to the LLL~\cite{shiAdiabaticApproximationAharonovCasher2024a}, and ideal bands have proven very useful in its study~\cite{paulShiningLightCollective2025, wolfIntrabandCollectiveExcitations2025, shiEffectsBerryCurvature2026}. Pentalayer graphene, on the other hand, poses a challenge to the quantum-geometric framework. Several studies suggest that the band gap of pentalayer graphene is too small to justify an isolated-band description~\cite{yuMoireFractionalChern2025, regnaultMoireCapacitorEffect2026}. Moreover, in certain models FCIs arise precisely where the bands overlap~\cite{zengSuperlatticeStabilizedFractionalChern2026}. Quantum-geometric theories of FCI stabilization largely rely on the properties of a single Chern band, calling their applicability to pentalayer graphene FCIs into question.

These findings motivate the search for a quantum-geometric notion of an ``ideal'' multiband system.
Several studies have extended the single-band conditions to the multiband case.
The trace condition is well-defined for multiband systems~\cite{ozawaRelationsTopologyQuantum2021}
and Roy's theorem~\cite{royBandGeometryFractional2014} similarly applies~\cite{parkerFieldtunedZerofieldFractional2026}.
Vortexability extends naturally due to its projector formalism, which at no point requires the projection to be onto a single band~\cite{ledwithVortexabilityUnifyingCriterion2023, fujimotoHigherVortexabilityZeroField2025}. Indeed, FCIs have been identified in inherently multiband vortexable systems~\cite{sarkarUnconventionalFractionalPhases2025b}. Nonetheless, a characterization of multiband GMP algebras is lacking.

In this work, we revisit the GMP algebra to ask how it may be realized in multiband systems.
To do so, we extend the Wang-Simon theorem~\cite{wangClosedBandProjectedDensity2025}, which states that the only closed commutation algebra of single-band projected density operators in two and three dimensions is GMP. For the multiband case, we find the following.
\begin{theorem}[multiband Wang-Simon]
    \label{th: multiband WS}
    Let $\bar{\rho}_{\boldsymbol{q}}$ be $n$-band projected density operators satisfying a closed commutation algebra, namely,
    \begin{equation}
        \label{eq: closed algebra}
        \left[\bar{\rho} _{\boldsymbol{q}_1}, \bar{\rho} _{\boldsymbol{q}_2}\right] = s_{\boldsymbol{q}_1, \boldsymbol{q}_2} \bar{\rho} _{\boldsymbol{q}_1 + \boldsymbol{q}_2},
    \end{equation}
    with $s_{\boldsymbol{q}_1, \boldsymbol{q}_2}$  the algebra's structure constants. 
    Then,
    \begin{enumerate}[label=\arabic*)]
        \item The non-Abelian Berry curvature is constant and $\propto \mathbb{1}_n$.
    \end{enumerate}
    If, in addition, the Berry curvature is nonzero,
    \begin{enumerate}[label=\arabic*), resume]
        \item The non-Abelian quantum geometric tensor is constant and $\propto \mathbb{1}_n$.
        \item The algebra is GMP ($s_{\boldsymbol{q}_1, \boldsymbol{q}_2}$ given by Eq.~\eqref{eq: GMP structure constants}).
    \end{enumerate}
\end{theorem}

The proof of Theorem~\ref{th: multiband WS} naturally leads us to a few conclusions regarding the irreducible representations ({irreps}) of the GMP algebra.
Throughout, we restrict ourselves to representations that respect lattice-translation symmetry.
We note that density operators are reducible if and only if they are decomposable~\cite{ReducibilityDecomposability, Thill2008}, i.e., can be written as a direct sum of density operators obeying the same GMP algebra. We will use both notions interchangeably.
\begin{theorem}
\label{th: irreps}
Let $\bar{\rho}_{\boldsymbol{q}}$ be $n$-band projected density operators satisfying a GMP algebra and let $C_{\textnormal{tot}} \neq 0$ be the total Chern number. Then, $\bar{\rho}_{\boldsymbol{q}}$ is irreducible if and only if $C_{\textnormal{tot}}$ and $n$ are coprime. GMP {irreps} are unique (up to a shift of lattice momentum).
\end{theorem}

Theorems~\ref{th: multiband WS} and~\ref{th: irreps} are our main results. 
The $n \mid C_{\text{tot}}$ case provides a trivial implementation of a multiband GMP algebra, 
namely, disjoint single bands each individually obeying the same GMP algebra.
The $n \nmid C_{\text{tot}}$ case hints at a GMP limit for multiband FCI host systems studied in Refs.~\cite{sarkarSymmetryBasedClassificationExact2025, 
sarkarUnconventionalFractionalPhases2025b,sarkarLatticeInducedSplittingConnectivity2026}, as we discuss later on.
Given the restrictions implied by both theorems, we consider another possible notion of closure in a multiband system,
\begin{equation}
    \label{eq: element-wise algebra}
    \left[
        \bar{\rho} ^{\alpha_1 \beta_1} _{\boldsymbol{q}_1}, \bar{\rho} ^{\alpha_2 \beta_2} _{\boldsymbol{q}_2}
    \right] = 
    \mathfrak{s}^{\alpha_1 \beta_1; \alpha_2 \beta_2} _{\gamma \delta; \boldsymbol{q}_1, \boldsymbol{q}_2} \bar{\rho} ^{\gamma \delta} _{\boldsymbol{q}_1 + \boldsymbol{q}_2},
\end{equation}
which we refer to as ``element-wise'' closure.
Such an algebra is also heavily restricted, as the following theorem shows.

\begin{theorem}
    \label{th: element-wise}
    Let $\bar{\rho}_{\boldsymbol{q}}$ be $n$-band projected density operators satisfying an element-wise closed commutation algebra (as in Eq.~\eqref{eq: element-wise algebra}). Then, 
    \begin{enumerate}[label=\arabic*)]
        \item Each single-band projected density operator $\bar{\rho}_{\boldsymbol{q}} ^{\alpha \alpha}$ satisfies a GMP algebra.
        \item The density operator is block-diagonal. Within each block, all bands have the same uniform Berry curvature, and the inter-band terms are generally nonzero.
    \end{enumerate}
    If the Berry curvature of a block is nonzero,
    \begin{enumerate}[label=\arabic*), resume]
        \item The block's Hilbert subspace is that of a Landau-level multiplet times internal degrees of freedom.
    \end{enumerate}
\end{theorem}

\emph{Preliminaries.}
Before proceeding to prove the theorems, we introduce some notation and definitions.
Let $\mathcal{P}$ be a projector onto a set of $n$ bands. The projected density operators are given by
\begin{gather}
    \label{eq: density operator definition}
    \begin{aligned}
        \bar{\rho} _{\boldsymbol{q}} \defeq &  \mathcal{P} \exp\left(i \boldsymbol{q} \cdot \boldsymbol{r}\right) \mathcal{P}
        \\  = & \int_{\text{BZ}} \frac{d^2k}{\left(2\pi\right)^2} \sum_{\alpha, \beta} | \alpha, \boldsymbol{k} + \boldsymbol{q} \rangle
        \left[\Lambda_{\boldsymbol{q}} \left(\boldsymbol{k}\right)\right]^{\alpha \beta} \langle \beta, \boldsymbol{k} |
    \end{aligned}
\end{gather}
with $\boldsymbol{r}$ the position operator, $|\alpha, \boldsymbol{k} \rangle = e^{i\boldsymbol{k} \cdot \boldsymbol{r}} | u_{\alpha, \boldsymbol{k}} \rangle$ the Bloch wavefunction of state $\alpha$ (not necessarily a band) and $u_{\alpha, \boldsymbol{k}} \left(\boldsymbol{r}\right)$ its periodic part. $\Lambda_{\boldsymbol{q}} \left(\boldsymbol{k}\right)$ is the form-factor matrix,
$
    \left[\Lambda_{\boldsymbol{q}} \left(\boldsymbol{k}\right)\right]^{\alpha \beta}
    \defeq \langle u_{\alpha, \boldsymbol{k} + \boldsymbol{q}} | u_{\beta, \boldsymbol{k}} \rangle
$ and integration in Eq.~\eqref{eq: density operator definition} is done over a single Brillouin zone (BZ).

Here and below, bold symbols denote spatial vectors. Their components carry Latin indices, whereas Greek indices label bands. Uppercase symbols typically denote matrices in band space, whereas lowercase ones denote scalars (with the exception of $\bar{\rho}_{\boldsymbol{q}}$, which is a matrix). Unless stated otherwise, matrix properties and operations (trace, Hermiticity, etc.) refer to objects as matrices in band space. For example, $\text{Tr} M = \sum_\alpha M^{\alpha \alpha}$ rather than $M_{xx} + M_{yy}$.

A commutation algebra is said to be GMP if its structure constants are given by
\begin{equation}
    \label{eq: GMP structure constants}
    s_{\boldsymbol{q}_1, \boldsymbol{q}_2} = 2i \sin \left(\frac{\Omega}{2} \boldsymbol{q}_1 \wedge \boldsymbol{q}_2\right) \frac{f\left(\boldsymbol{q}_1\right) f\left(\boldsymbol{q}_2\right)}{f\left(\boldsymbol{q}_1 + \boldsymbol{q}_2\right)},
\end{equation} 
where $\Omega$ is a constant and $f\left(\boldsymbol{q}\right)$ is called the form-factor function. Here,
$\boldsymbol{q}_1 \wedge \boldsymbol{q}_2 \defeq \epsilon_{ab} q_1 ^a q_2 ^b$ with $\epsilon_{ab}$ the antisymmetric tensor ($\epsilon_{12} = 1 = -\epsilon_{21}$).
In this Letter we focus on the two-dimensional case, though Eq.~\eqref{eq: GMP structure constants} may be extended to three dimensions as well~\cite{wangClosedBandProjectedDensity2025}.
LLs each satisfy the GMP algebra with $|\Omega| = \ell_B ^2$ and level-dependent form factors (here $\ell_B$ is the magnetic length).

\emph{Proof of Theorem~\ref{th: multiband WS}.}
The first steps of the proof follow those of Ref.~\cite{wangClosedBandProjectedDensity2025}. 
Substituting Eq.~\eqref{eq: density operator definition} into Eq.~\eqref{eq: closed algebra}, one finds
\begin{equation}
    \label{eq: closed condition}
    s_{\boldsymbol{q}_1,  \boldsymbol{q}_2}
    \Lambda _{\boldsymbol{q}_1 + \boldsymbol{q}_2} \left(\boldsymbol{k}\right)
    =
    \Lambda _{\boldsymbol{q}_1}
    \left(\boldsymbol{k} + \boldsymbol{q}_2\right)
    \Lambda _{\boldsymbol{q}_2} \left(\boldsymbol{k}\right) - \left(\boldsymbol{q}_1 \leftrightarrow \boldsymbol{q}_2\right).
\end{equation}
We set $\boldsymbol{q}_1 = \boldsymbol{q} - \boldsymbol{\delta}$ and $\boldsymbol{q}_2 = \boldsymbol{\delta}$, and expand in powers of $\boldsymbol{\delta}$. 
Since $\bar{\rho}_{0} = \mathcal{P}$ and commutes with all other density operators, $s_{\boldsymbol{q}, 0} \equiv 0$ and the leading order is trivially satisfied: $\Lambda_{0} \left(\boldsymbol{k}\right) \equiv \mathbb{1}_n$ and the right-hand side is zero. Matching $\mathcal{O}\left(\delta\right)$ terms, we obtain
\begin{gather}
\begin{aligned}
    \label{eq: covariant derivative}
    \boldsymbol{h} \left(\boldsymbol{q}\right)
    \Lambda _{\boldsymbol{q}} \left(\boldsymbol{k}\right)
    = & 
    \boldsymbol{\partial}_{\boldsymbol{k}} \Lambda _{\boldsymbol{q}} \left(\boldsymbol{k}\right)
    \\ & + i \left(
            \Lambda _{\boldsymbol{q}}
        \left(\boldsymbol{k}\right) \boldsymbol{\mathcal{A}} \left(\boldsymbol{k}\right) - \boldsymbol{\mathcal{A}} \left(\boldsymbol{k} + \boldsymbol{q} \right) \Lambda _{\boldsymbol{q}} \left(\boldsymbol{k}\right)\right)
\end{aligned}
\end{gather}
where $
    \boldsymbol{\mathcal{A}}_{\alpha \beta} \left(\boldsymbol{k}\right) \defeq i \langle u_{\alpha, \boldsymbol{k}} | \boldsymbol{\partial}_{\boldsymbol{k}} |
    u_{\beta, \boldsymbol{k}} \rangle
$ is the non-Abelian Berry connection and
$
    \boldsymbol{h}\left(\boldsymbol{q}\right) \defeq \boldsymbol{\partial}_{\boldsymbol{q}'} s_{\boldsymbol{q},  \boldsymbol{q}'} \big| _{\boldsymbol{q}' = 0}
$.
The right-hand side takes the form of a covariant derivative.
Expanding Eq.~\eqref{eq: covariant derivative} for small $\boldsymbol{q}$, we find
\begin{equation}
    \label{eq: Berry condition}
    h_a\left(\boldsymbol{q}\right)
    = iq^b \mathcal{F}_{ab} \left(\boldsymbol{k}\right) + \mathcal{O}\left(q^2\right)
\end{equation}
where
$
    \mathcal{F}_{ab} \left(\boldsymbol{k}\right) \defeq \partial_a \mathcal{A}_b \left(\boldsymbol{k}\right) - \partial_b \mathcal{A}_a \left(\boldsymbol{k}\right)
        - i \left[\mathcal{A}_a \left(\boldsymbol{k}\right), \mathcal{A}_b \left(\boldsymbol{k}\right)\right]
$ is the non-Abelian Berry curvature. Eq.~\eqref{eq: Berry condition} yields the first constraint: to match the $\boldsymbol{k}$-independent, scalar quantity on the left-hand side, $\mathcal{F}$ must be constant and proportional to the identity.
\hfill $\square_1$

Henceforth, we denote $\mathcal{F}_{ab} = -\Omega \epsilon_{ab} \mathbb{1}_n$ (the sign is chosen to match Ref.~\cite{wangClosedBandProjectedDensity2025}) and assume $\Omega \neq 0$. 
We now choose the Abelian, non-BZ-periodic gauge
\begin{equation}
    \label{eq: gauge choice}
    \mathcal{A}_a = \frac{1}{2} \Omega \epsilon_{ab} \left(k^b - k_0 ^b\right),
\end{equation}
simplifying Eq.~\eqref{eq: covariant derivative} 
to $\partial_a \Lambda_{\boldsymbol{q}} \left(\boldsymbol{k}\right) = w_a \left(\boldsymbol{q}\right) \Lambda_{\boldsymbol{q}} \left(\boldsymbol{k}\right)$, where
$w_a \left(\boldsymbol{q}\right) \defeq h_{a} \left(\boldsymbol{q}\right) + i\left(\Omega / 2\right) \epsilon_{ab} q^b$. Thus
\begin{equation}
    \label{eq: k k0 solution}
    \Lambda_{\boldsymbol{q}} \left(\boldsymbol{k}\right) = \exp\left(\left(\boldsymbol{k} - \boldsymbol{k}_0\right) \cdot \boldsymbol{w} \left(\boldsymbol{q}\right)\right) \Lambda_{\boldsymbol{q}} \left(\boldsymbol{k}_0\right),
\end{equation}
which, when plugged back into Eq.~\eqref{eq: closed condition}, yields
\begin{gather}
    \begin{aligned}
        & s_{\boldsymbol{q}_1,  \boldsymbol{q}_2} 
        \Lambda _{\boldsymbol{q}_1 + \boldsymbol{q}_2} \left(\boldsymbol{k}_0\right)
        \\ & \quad =
        \exp\left(\left(\boldsymbol{k} - \boldsymbol{k}_0\right)\cdot\left(\boldsymbol{w}\left(\boldsymbol{q}_1\right) + \boldsymbol{w}\left(\boldsymbol{q}_2\right) - \boldsymbol{w}\left(\boldsymbol{q}_1 + \boldsymbol{q}_2\right)\right)\right)
        \\ & \quad\quad \cdot \left(
        e^{\boldsymbol{q}_2 \cdot \boldsymbol{w} \left(\boldsymbol{q}_1\right)} \Lambda_{\boldsymbol{q}_1} \left(\boldsymbol{k}_0\right)
        \Lambda_{\boldsymbol{q}_2} \left(\boldsymbol{k}_0\right)
        - 
        \left(\boldsymbol{q}_1 \leftrightarrow \boldsymbol{q_2}\right)
        \right).
    \end{aligned}
\end{gather}
Since the left-hand side is $\boldsymbol{k}$-independent, $\boldsymbol{w}$ must obey the Cauchy equation $\boldsymbol{w}\left(\boldsymbol{q}_1 + \boldsymbol{q}_2\right) = \boldsymbol{w}\left(\boldsymbol{q}_1\right) + \boldsymbol{w}\left(\boldsymbol{q}_2\right)$. The only continuous solutions are linear in $\boldsymbol{q}$~\cite{wangClosedBandProjectedDensity2025, Kuczma2009}, which, together with Eq.~\eqref{eq: Berry condition}, implies $w_a \left(\boldsymbol{q}\right) = -i \left(\Omega / 2\right) \epsilon_{ab} q^b$. Eq.~\eqref{eq: closed condition} may now be conveniently rewritten as
\begin{gather}
    \label{eq: commutator-anticommutator}
    \begin{aligned}
        s_{\boldsymbol{q}_1,  \boldsymbol{q}_2}
        \Lambda _{\boldsymbol{q}_1 + \boldsymbol{q}_2} \left(\boldsymbol{k}_0\right)
        = &
        \cos \left(\frac{\Omega}{2}  \boldsymbol{q}_1 \wedge \boldsymbol{q}_2\right)
            \left[\Lambda_{\boldsymbol{q}_1} \left(\boldsymbol{k}_0\right), 
            \Lambda_{\boldsymbol{q}_2} \left(\boldsymbol{k}_0\right)\right]
        \\ + & i\sin \left(\frac{\Omega}{2}  \boldsymbol{q}_1 \wedge \boldsymbol{q}_2\right)
            \{\Lambda_{\boldsymbol{q}_1} \left(\boldsymbol{k}_0\right), 
            \Lambda_{\boldsymbol{q}_2} \left(\boldsymbol{k}_0\right)\}
    \end{aligned}
\end{gather}
with $\{\cdot, \cdot\}$ the anticommutator.
We expand for small $\boldsymbol{q}_{1,2}$. In the gauge we have chosen, the linear term in $\Lambda_{\boldsymbol{q}} \left(\boldsymbol{k}_0\right)$ vanishes and we may write $\Lambda_{\boldsymbol{q}} \left(\boldsymbol{k}_0\right) = \mathbb{1}_n - \frac{1}{2} q_a q_b \mathcal{G}^{ab} \left(\boldsymbol{k}_0\right) + \mathcal{O}\left(q^3\right)$ with $\mathcal{G}^{ab} _{\alpha \beta} \left(\boldsymbol{k}\right) \defeq \langle \partial ^a u_{\alpha, \boldsymbol{k}} |\left(1 - \mathcal{P}_{\boldsymbol{k}}\right)| \partial ^b u_{\beta, \boldsymbol{k}} \rangle$ the non-Abelian quantum geometric tensor.  We find
\begin{gather}
    \label{eq: metric quartic}
    \begin{aligned}
        s_{\boldsymbol{q}_1, \boldsymbol{q}_2} = & i \sin \left(\frac{1}{2} \Omega \boldsymbol{q}_1 \wedge \boldsymbol{q}_2\right)\left(2 + \left(q_1 ^a q_2 ^b + q_2 ^a q_1 ^b\right)
        \mathcal{G}_{ab} \left(\boldsymbol{k}_0\right)\right)    
        \\ & + \frac{1}{4}q_1 ^a q_1 ^b q_2 ^c q_2 ^d \left[\mathcal{G}_{ab} \left(\boldsymbol{k}_0\right), 
        \mathcal{G}_{cd} \left(\boldsymbol{k}_0\right)\right]
        + \mathcal{O} \left(q^5\right).
    \end{aligned}
\end{gather}

Eq.~\eqref{eq: metric quartic} may be split into its trace and traceless parts,
$\tilde{\mathcal{G}}_{ab} \defeq \mathcal{G}_{ab} - \frac{1}{n} \text{Tr} \mathcal{G}_{ab} \mathbb{1}_n$. The trace part commutes with everything, so the traceless part reads
\begin{gather}
    \begin{aligned}
        & i \frac{\Omega}{2} \left(\boldsymbol{q}_1 \wedge \boldsymbol{q}_2\right)
        \left(q_1 ^a q_2 ^b + q_2 ^a q_1 ^b\right)\tilde{\mathcal{G}}_{ab}\left(\boldsymbol{k}_0\right)
        \\ & \quad + \frac{1}{4}q_1 ^a q_1 ^b q_2 ^c q_2 ^d \left[\tilde{\mathcal{G}}_{ab} \left(\boldsymbol{k}_0\right), 
        \tilde{\mathcal{G}}_{cd} \left(\boldsymbol{k}_0\right)\right]
        = 0.
    \end{aligned}
\end{gather}
Applying it to $\boldsymbol{q}_1, \boldsymbol{q}_2 = \boldsymbol{q}, \boldsymbol{q}'$ and $\boldsymbol{q}_1, \boldsymbol{q}_2 = \boldsymbol{q}, \boldsymbol{q} + \boldsymbol{q}'$, and taking the difference, we obtain
\begin{gather}
    \begin{aligned}
        \label{eq: traceless condition}
        & i \Omega \left(\boldsymbol{q} \wedge \boldsymbol{q}'\right)
        G\left(\boldsymbol{k}_0; \boldsymbol{q}\right)
        \\ & \quad + \frac{1}{4} \left(q ^c {q'}^d + {q'}^c q^d\right) \left[G\left(\boldsymbol{k}_0; \boldsymbol{q}\right), 
        \tilde{\mathcal{G}}_{cd} \left(\boldsymbol{k}_0\right)\right]
        = 0
    \end{aligned}
\end{gather}
where we have defined $G\left(\boldsymbol{k}_0; \boldsymbol{q}\right) \defeq q^a q^b \tilde{\mathcal{G}}_{ab} \left(\boldsymbol{k}_0\right)$. Since $\mathcal{G}_{ab} ^\dagger = \mathcal{G}_{ba}$ and $q^a q^b$ is symmetric in $a \leftrightarrow b$, $G$ is a sum of Hermitian matrices and is itself Hermitian. Multiplying Eq.~\eqref{eq: traceless condition} by $G\left(\boldsymbol{k}_0; \boldsymbol{q}\right)$ and taking the trace, we find the commutator part vanishes by the trace's cyclic property, leaving $\text{Tr} G^2\left(\boldsymbol{k}_0; \boldsymbol{q}\right) = 0$. Since $G$ is Hermitian, it must vanish for any $\boldsymbol{q}$. By choosing $\hat{q} = \left(1,0\right), \left(0,1\right), \left(1,\pm 1\right) / \sqrt{2}$,
we find the spatially symmetric part of $\tilde{\mathcal{G}}$ vanishes. By claim (1) the antisymmetric part also drops out, so $\tilde{\mathcal{G}} \left(\boldsymbol{k}_0\right) \equiv 0$, namely, $\mathcal{G} \left(\boldsymbol{k}_0\right) \propto \mathbb{1}_n$~\cite{noteZeroBerryCurvature}. The commutator in Eq.~\eqref{eq: metric quartic} drops, and it is evident that $\mathcal{G} \left(\boldsymbol{k}_0\right)$ cannot depend on $\boldsymbol{k}_0$.
\hfill $\square_2$

The commutator in Eq.~\eqref{eq: commutator-anticommutator} now contributes at order $\mathcal{O}\left(q_1 ^3 q_2 ^3\right)$.
For $\boldsymbol{q}_1, \boldsymbol{q}_2 = \boldsymbol{q}, \boldsymbol{\delta}$ we obtain
$
    s_{\boldsymbol{q}, \boldsymbol{\delta}} \Lambda_{\boldsymbol{q} + \boldsymbol{\delta}} \left(\boldsymbol{k}_0\right)
    = i\Omega \left(\boldsymbol{q} \wedge \boldsymbol{\delta}\right) \Lambda_{\boldsymbol{q}} \left(\boldsymbol{k}_0\right) + \mathcal{O}\left(\delta ^3\right)
$. Therefore, $\boldsymbol{\partial}_{\boldsymbol{q}} \Lambda_{\boldsymbol{q}} \left(\boldsymbol{k}_0\right) = \boldsymbol{v}\left(\boldsymbol{q}\right) \Lambda_{\boldsymbol{q}} \left(\boldsymbol{k}_0\right)$ with $\boldsymbol{v} \propto \mathbb{1}_n$. The solution reads
$\Lambda_{\boldsymbol{q}} \left(\boldsymbol{k}_0\right) = \exp\left(\int_0 ^1 dt \boldsymbol{q} \cdot \boldsymbol{v}\left(t\boldsymbol{q}\right)\right) \Lambda_{0}\left(\boldsymbol{k}_0\right)$. Since $\Lambda_0 \left(\boldsymbol{k}_0\right) = \mathbb{1}_n$, it follows that $\Lambda_{\boldsymbol{q}} \left(\boldsymbol{k}_0\right) \propto \mathbb{1}_n$ inside a singularity-free disk around $\boldsymbol{q}=0$. Eq.~\eqref{eq: commutator-anticommutator} may be used to extend this to all $\boldsymbol{q}$. Denoting the exponential factor by $f\left(\boldsymbol{q}\right)$ and applying Eq.~\eqref{eq: k k0 solution}, we find, in the gauge of Eq.~\eqref{eq: gauge choice},
\begin{equation}
    \label{eq: abelian gauge form factors}
    \Lambda_{\boldsymbol{q}} \left(\boldsymbol{k}\right) = e^{-i\frac{\Omega}{2} \left(\boldsymbol{k} - \boldsymbol{k}_0\right) \wedge \boldsymbol{q}} f\left(\boldsymbol{q}\right) \mathbb{1}_n.
\end{equation}
By Eq.~\eqref{eq: density operator definition}, the density operators are diagonal in this basis with identical form factors. Eq.~\eqref{eq: closed condition} decomposes into single-band-like conditions and gives the GMP form for $s_{\boldsymbol{q}_1, \boldsymbol{q}_2}$.
\hfill $\square$

As a corollary, we find that, as in the single-band case, the commutation algebra closes if and only if the multiplication algebra closes~\cite{wangClosedBandProjectedDensity2025}. The multiplication algebra structure constants take the form of $s_{\boldsymbol{q}_1, \boldsymbol{q}_2}$ with $2i \sin\left(\left(\Omega / 2\right) \boldsymbol{q}_1 \wedge \boldsymbol{q}_2\right)$ replaced by $\exp\left(i\left(\Omega / 2\right) \boldsymbol{q}_1 \wedge \boldsymbol{q}_2\right)$.

The diagonal form suggests a decomposition into single-band projected density operators. However, $|u_{\alpha, \boldsymbol{k}} \rangle$ do not necessarily form genuine bands. Although $\text{Span} \{|u^1 \rangle, \dots, |u^n \rangle \}$ is periodic in momentum space,
each $\text{Span}\{|u^\alpha \rangle\}$ need not be. States in different Brillouin zones may be related by a sewing matrix
\begin{equation}
    \label{eq: sewing matrix}
    |\alpha, \boldsymbol{k} + \boldsymbol{g} \rangle
    = \sum_{\beta} S^{\alpha \beta} \left(\boldsymbol{k}, \boldsymbol{g}\right) |\beta, \boldsymbol{k} \rangle
\end{equation}
with $\boldsymbol{g}$ a reciprocal lattice vector.
If $S\left(\boldsymbol{k}, \boldsymbol{g}_1\right), S\left(\boldsymbol{k}, \boldsymbol{g}_2\right)$ are simultaneously diagonalizable, their common eigenbasis is a well-defined band basis ($|\alpha, \boldsymbol{k} + \boldsymbol{g} \rangle = |\alpha, \boldsymbol{k}\rangle$ up to a phase). We proceed to examine under what conditions this can be done while keeping the form factors diagonal, leading us to Theorem~\ref{th: irreps} and its proof.

\emph{Proof of Theorem~\ref{th: irreps}.}
Acting with the diagonal density operators (Eqs.~\eqref{eq: density operator definition},~\eqref{eq: abelian gauge form factors}) on Eq.~\eqref{eq: sewing matrix}, we obtain
\begin{equation}
    \label{eq: diagonal density sewing}
    |\alpha, \boldsymbol{k} + \boldsymbol{q} + \boldsymbol{g} \rangle
    = 
    e^{-i\frac{\Omega}{2} \boldsymbol{q} \wedge \boldsymbol{g}}
    \sum_{\beta} S^{\alpha \beta} \left(\boldsymbol{k}, \boldsymbol{g}\right)
    |\beta, \boldsymbol{k} + \boldsymbol{q}\rangle.
\end{equation}
Hence,
$S\left(\boldsymbol{k} + \boldsymbol{q}, \boldsymbol{g}\right) = 
e^{-i\frac{\Omega}{2} \boldsymbol{q} \wedge \boldsymbol{g}}
S\left(\boldsymbol{k}, \boldsymbol{g}\right)$, which implies that $S$ takes the form $S\left(\boldsymbol{k}, \boldsymbol{g}\right) = e^{-i\frac{\Omega}{2} \boldsymbol{k} \wedge \boldsymbol{g}} S_0 \left(\boldsymbol{g}\right)$.
The sewing matrices must satisfy a cocycle condition (see, e.g., Ref.~\cite{meraUniquenessLandauLevels2024} for the single-band case)
\begin{equation}
    \label{eq: sewing consistency}
    S\left(\boldsymbol{k} + \boldsymbol{g}_1, \boldsymbol{g}_2\right)
    S\left(\boldsymbol{k}, \boldsymbol{g}_1\right)
    = S\left(\boldsymbol{k} + \boldsymbol{g}_2, \boldsymbol{g}_1\right)
    S\left(\boldsymbol{k}, \boldsymbol{g}_2\right),
\end{equation}
which, with this form and the shorthand notation $S_j = S_0 \left(\boldsymbol{g}_j\right)$, becomes
\begin{equation}
    \label{eq: S12 commutation relations}
    S_2
    S_1
    = e^{i \Omega \boldsymbol{g}_1 \wedge \boldsymbol{g}_2}
    S_1
    S_2.
\end{equation}
Recall that $\boldsymbol{g}_1 \wedge \boldsymbol{g}_2 = A_{\text{BZ}}$ and that the total Chern number $C_{\text{tot}}$ is given by $A_{\text{BZ}} \text{Tr} \mathcal{F}_{12} /2\pi = -n\Omega A_{\text{BZ}} / 2\pi$. Hence, $\Omega \boldsymbol{g}_1 \wedge \boldsymbol{g}_2 = -2\pi C_{\text{tot}} / n$. If $n$ divides $C_\text{tot}$, the matrices $S_1$ and $S_2$ commute, providing a well-defined band basis.
The unitary transformation to this basis is $\boldsymbol{k}$-independent and preserves $\Lambda_{\boldsymbol{q}}\left(\boldsymbol{k}\right) \propto \mathbb{1}_n$. Therefore, $\bar{\rho}_{\boldsymbol{q}}$ decomposes into individual bands.

More generally, if $n$ and $C_{\text{tot}}$ are not coprime, let $C_{\text{tot}}' / n'$ be the reduced form of $C_{\text{tot}} / n$. It is straightforward to verify that $S_1$ and $S_2 ^{n'}$ commute. Let $v_1$ be a common eigenvector and consider
\begin{equation}
    \label{eq: V subspace}
    \mathcal{V}_1 \defeq \text{Span}\{v_1, S_2 v_1, S_2 ^2 v_1, \dots, S_2 ^{n' - 1} v_1\},
\end{equation}
an $n'$-dimensional subspace invariant under both 
$S_1$ and $S_2$ (Lemma~\ref{lemma: V subspaces}, \emph{End Matter}). Repeating this process with $v_j \in \left(\mathcal{V}_1 \oplus \dots \oplus \mathcal{V}_{j-1}\right)^\perp$, we obtain a decomposition of the band space as $\mathcal{V}_1 \oplus \dots \oplus \mathcal{V}_{n / n'}$. Similarly to the $n \mid C_{\text{tot}}$ case, the unitary transformation to the $\{S_2 ^j v_i\}_{1 \le i \le n/n'} ^{0\le j \le n' - 1}$ basis is $\boldsymbol{k}$-independent and hence $\bar{\rho}_{\boldsymbol{q}}$ decomposes into $n/n'$ blocks of size $n'$. Since all obey the same GMP algebra, all have the same Berry curvature (Lemma~\ref{lemma: uniqeness}, \emph{End Matter}) and each block must have an integer Chern number of $n' \cdot C_{\text{tot}} / n = C_{\text{tot}}'$.
This concludes the first direction ($C_{\text{tot}}$ and $n$ not coprime implies reducibility).

As for the converse, suppose $\bar{\rho}_{\boldsymbol{q}}$ is decomposable as $\bigoplus_{j=1} ^{m} \bar{\rho}_{\boldsymbol{q}} ^{(j)}$ with $m>1$, where each $\bar{\rho}_{\boldsymbol{q}} ^{(j)}$ is an {irrep} satisfying the GMP algebra of $\bar{\rho}_{\boldsymbol{q}}$ with $n_j$ bands and total Chern number $C_j$. Since $\bar{\rho}_{\boldsymbol{q}} ^{(j)}$ respect lattice translations, $C_j \in \mathbb{Z}$. Since all $\bar{\rho}_{\boldsymbol{q}} ^{(j)}$ obey the same GMP algebra, they have the same Berry curvature, namely, $C_j/n_j$ is independent of $j$. The proof of the previous direction implies every $C_j$ and $n_j$ are coprime, which can only be if all $C_j$'s are equal and all $n_j$'s are equal. As a result, $n = mn_1$ and $C_{\text{tot}} = mC_1$, with $m > 1$ a common divisor. Lastly, irrep uniqueness follows from Lemma~\ref{lemma: uniqeness}.
\hfill $\square$

\emph{Proof of Theorem~\ref{th: element-wise}.}
Let $\alpha,\beta,\dots$ be a genuine band decomposition and let us consider an element-wise closed algebra (Eq.~\eqref{eq: element-wise algebra}).
Its structure tensor $\mathfrak{s}$ is highly restricted by the identity $\mathcal{P}_\alpha \mathcal{P}_\beta = \delta_{\alpha\beta} \mathcal{P}_{\alpha}$ ($\mathcal{P}_\alpha$ is the projector onto band $\alpha$), which implies
\begin{equation}
    \left[\bar{\rho} ^{\alpha_1 \beta_1} _{\boldsymbol{q}_1}, \bar{\rho} ^{\alpha_2 \beta_2}_{\boldsymbol{q}_2}\right]
    = \# \delta^{\alpha_2 \beta_1} \bar{\rho} ^{\alpha_1 \beta_2} _{\boldsymbol{q}_1 + \boldsymbol{q}_2}
    + \# \delta^{\alpha_1 \beta_2} \bar{\rho} ^{\alpha_2 \beta_1} _{\boldsymbol{q}_1 + \boldsymbol{q}_2}.
\end{equation}
In particular, for $\alpha_1 = \beta_1 = \alpha_2 = \beta_2$, the conditions for the Wang-Simon theorem hold and each $\bar{\rho}_{\boldsymbol{q}} ^{\alpha\alpha}$ satisfies a GMP algebra~\cite{wangClosedBandProjectedDensity2025}.
\hfill $\square_1$

To obtain the other terms in $\mathfrak{s}$, it suffices to study the closed multiplication algebra
$
    \bar{\rho} ^{\alpha \beta} _{\boldsymbol{q}_1} \bar{\rho} ^{\beta \gamma} _{\boldsymbol{q}_2} = \mathfrak{c} ^{\alpha \beta \gamma} _{\boldsymbol{q}_1, \boldsymbol{q}_2}
    \bar{\rho} ^{\alpha \gamma} _{\boldsymbol{q}_1 + \boldsymbol{q}_2}
$, where we have defined a new set of constants $\mathfrak{c} ^{\alpha \beta \gamma} _{\boldsymbol{q}_1, \boldsymbol{q}_2}$
that contain the remaining information on the nonzero entries of $\mathfrak{s}$.
It yields a condition on the form factors similar to Eq.~\eqref{eq: closed condition},
\begin{equation}
    \label{eq: multiplication condition}
    \mathfrak{c}^{\alpha \beta \gamma} _{\boldsymbol{q}_1,  \boldsymbol{q}_2}
    \Lambda^{\alpha \gamma} _{\boldsymbol{q}_1 + \boldsymbol{q}_2} \left(\boldsymbol{k}\right)
    =
    \Lambda^{\alpha \beta} _{\boldsymbol{q}_1}
    \left(\boldsymbol{k} + \boldsymbol{q}_2\right)
    \Lambda^{\beta \gamma} _{\boldsymbol{q}_2} \left(\boldsymbol{k}\right).
\end{equation}

It is instructive to inspect the case $\beta = \alpha \neq \gamma$. Since $\bar{\rho}_{\boldsymbol{q}} ^{\alpha\alpha}$ obeys a GMP algebra, its form factors in the gauge of Eq.~\eqref{eq: gauge choice} are given by Eq.~\eqref{eq: abelian gauge form factors}. Choosing $\boldsymbol{k}_0 = 0$ and shifting $\boldsymbol{q}_1 \to \boldsymbol{q}_1 - \boldsymbol{q}_2$, we may write 
\begin{gather}
    \begin{aligned}
        \mathfrak{c}^{\alpha \alpha \gamma} _{\boldsymbol{q}_1 - \boldsymbol{q}_2,  \boldsymbol{q}_2}
        \Lambda^{\alpha \gamma} _{\boldsymbol{q}_1} \left(\boldsymbol{k}\right)
        = &
        e^{i\frac{\Omega_\alpha}{2} \boldsymbol{q}_1 \wedge \boldsymbol{q}_2}
        f_\alpha\left(\boldsymbol{q}_1 - \boldsymbol{q}_2\right)
        \\ & \cdot e^{i\frac{\Omega_\alpha}{2} \left(\boldsymbol{q}_1 - \boldsymbol{q}_2\right) \wedge \boldsymbol{k}}
        \Lambda^{\alpha \gamma} _{\boldsymbol{q}_2} \left(\boldsymbol{k}\right),
    \end{aligned}
\end{gather}
with $\Omega_\alpha$ the uniform Berry curvature of band $\alpha$ and $f_\alpha$ its form-factor function.
Matching $\boldsymbol{k}$ dependence on both sides yields
\begin{equation}
    \label{eq: element-wise form factors}
    \Lambda^{\alpha \gamma} _{\boldsymbol{q}} \left(\boldsymbol{k}\right) \defeq e^{i\frac{\Omega_\alpha}{2} \boldsymbol{q} \wedge \boldsymbol{k}} \lambda^{\alpha \gamma} _{\boldsymbol{q}} \chi^{\alpha \gamma} \left(\boldsymbol{k}\right)
\end{equation}
where $\lambda^{\alpha \gamma} _{\boldsymbol{q}}$ are $\boldsymbol{k}$-independent (and possibly identically zero) and $\chi^{\alpha \gamma} \left(\boldsymbol{k}\right)$ are smooth functions of $\boldsymbol{k}$, normalized such that $\chi^{\alpha \gamma} \left(0\right) = 1$. 
We note that $\lambda^{\alpha \gamma} \not\equiv 0$ defines an equivalence relation between bands.
Reflexivity follows from the intra-band GMP, symmetry from $\left[\Lambda^{\alpha \beta}_{\boldsymbol{q}} \left(\boldsymbol{k}\right)\right]^* \equiv \Lambda^{ \beta \alpha}_{-\boldsymbol{q}} \left(\boldsymbol{k} + \boldsymbol{q}\right)$, and transitivity from Eq.~\eqref{eq: multiplication condition}. We refer to its equivalence classes as ``blocks'', since they result in a block-diagonal structure of $\bar{\rho}_{\boldsymbol{q}}$. 

For $\alpha \neq \beta = \gamma$, Eq.~\eqref{eq: multiplication condition} becomes
\begin{gather}
    \label{eq: beta-gamma consistency}
    \begin{aligned}
        \mathfrak{c}^{\alpha \gamma \gamma} _{\boldsymbol{q}_1,  \boldsymbol{q}_2}
        \lambda^{\alpha \gamma} _{\boldsymbol{q}_1 + \boldsymbol{q}_2} \chi^{\alpha \gamma} \left(\boldsymbol{k}\right)
        = & e^{i\frac{\Omega_\alpha - \Omega_{\gamma}}{2} \boldsymbol{k} \wedge \boldsymbol{q}_2}
        \chi^{\alpha \gamma} \left(\boldsymbol{k} + \boldsymbol{q}_2\right)
        \\ & \cdot
        e^{i\frac{\Omega_\alpha}{2} \boldsymbol{q}_1 \wedge \boldsymbol{q}_2}
        \lambda^{\alpha \gamma} _{\boldsymbol{q}_1}
        \lambda^{\gamma \gamma} _{\boldsymbol{q}_2}.
    \end{aligned}
\end{gather}
Eq.~\eqref{eq: beta-gamma consistency} is satisfied if $\alpha$ and $\gamma$ belong to different blocks.
If $\alpha$ and $\gamma$ belong to the same block, $\lambda^{\alpha \gamma} \not\equiv 0$ and $\boldsymbol{k}$-dependence must match on both sides. 
For $\boldsymbol{q}_1$ such that $\lambda_{\boldsymbol{q}_1} ^{\alpha \gamma} \neq 0$ and $|\boldsymbol{q}_2|$ small enough that $\chi^{\alpha \gamma} \left(\boldsymbol{q}_2\right) \neq 0$ and $\lambda_{\boldsymbol{q}_2} ^{\gamma \gamma} \neq 0$, we may divide
Eq.~\eqref{eq: beta-gamma consistency} by itself at $\boldsymbol{k}=0$, to obtain
\begin{equation}
    \label{eq: chi condition}
    \chi^{\alpha \gamma} \left(\boldsymbol{k}\right) \chi^{\alpha \gamma} \left(\boldsymbol{q}_2\right)
    = \chi^{\alpha \gamma} \left(0\right) \chi^{\alpha \gamma} \left(\boldsymbol{k} + \boldsymbol{q}_2\right)
    e^{i\frac{\Omega_\alpha - \Omega_{\gamma}}{2} \boldsymbol{k} \wedge \boldsymbol{q}_2}.
\end{equation}
The left-hand side is symmetric under $\boldsymbol{k} \leftrightarrow \boldsymbol{q}_2$. The right-hand side is symmetric if and only if $\Omega_\alpha = \Omega_\gamma$. We conclude that bands within the same block all have the same Berry curvature. 
\hfill $\square_2$

In all that follows, we restrict the discussion to a single block. 
Different blocks commute trivially and act on mutually orthogonal Hilbert spaces. 
In the gauge where $\chi \equiv 1$ (Lemma~\ref{lemma: chi1}, \emph{End Matter}), we obtain
\begin{equation}
    \label{eq: element-wise structure constants}
    \mathfrak{c}^{\alpha \beta \gamma} _{\boldsymbol{q}_1,  \boldsymbol{q}_2}
    = e^{i\frac{\Omega}{2} \boldsymbol{q}_1 \wedge \boldsymbol{q}_2} 
    \frac{\lambda^{\alpha \beta} _{\boldsymbol{q}_1}
    \lambda^{\beta \gamma} _{\boldsymbol{q}_2}}{\lambda^{\alpha \gamma} _{\boldsymbol{q}_1 + \boldsymbol{q}_2}}
\end{equation}
except possibly at points where $\lambda^{\alpha \gamma} _{\boldsymbol{q}_1 + \boldsymbol{q}_2} = 0$. The structure constants strongly resemble those of the multiplication algebra implied by a strict GMP. Together with claim (1), this observation suggests referring to closed element-wise algebras as ``element-wise GMP''.

We proceed to characterize the possible forms of $\lambda^{\alpha \gamma} _{\boldsymbol{q}}$ assuming $\Omega \neq 0$.
Let us define the twisted momentum translation operators,
\begin{equation}
    t_{\boldsymbol{q}} |u^\alpha _{\boldsymbol{k}} \rangle = e^{-i\frac{1}{2} \Omega \boldsymbol{q} \wedge \boldsymbol{k}} |u_{\boldsymbol{k} + \boldsymbol{q}} ^\alpha \rangle,
\end{equation}
defined in the $\chi \equiv 1$ gauge.
The operators close under multiplication up to a phase ($t_{\boldsymbol{q}_1} t_{\boldsymbol{q}_2} = e^{-i\frac{\Omega}{2} \boldsymbol{q}_1 \wedge \boldsymbol{q}_2} t_{\boldsymbol{q}_1 + \boldsymbol{q}_2}$), are unitary ($\langle t_{\boldsymbol{q}} u^\alpha _{\boldsymbol{k}_1} | t_{\boldsymbol{q}} u^\gamma _{\boldsymbol{k}_2} \rangle = \langle u^\alpha _{\boldsymbol{k}_1} | u^\gamma _{\boldsymbol{k}_2} \rangle$) and thus form a group. The group is strongly continuous (in the sense that $\lim_{q \to 0} t_{\boldsymbol{q}} |v\rangle = |v\rangle$ for any state $|v\rangle$) and is uniquely generated by the magnetic translation operators $T_{x,y}$ ($t_{\boldsymbol{q}} \equiv \exp\left(i \boldsymbol{q} \cdot \boldsymbol{T}\right)$)~\cite{stoneOneParameterUnitaryGroups1932}, which obey the Heisenberg algebra $\left[T_x, T_y\right] = i\Omega$.

Let $\mathcal{H}_{\boldsymbol{k}} = \text{Span}\{|u^1 _{\boldsymbol{k}} \rangle, \dots, |u^n _{\boldsymbol{k}} \rangle \}$ be the Hilbert subspace at momentum $\boldsymbol{k}$.
Since any state can be written as $|u_{\boldsymbol{k}} ^\alpha \rangle = t_{\boldsymbol{k}} |u_0 ^\alpha \rangle$, it suffices to characterize $\mathcal{H}_0$ (or any $\mathcal{H}_{\boldsymbol{k}_0}$ for that matter). By the Stone-von Neumann theorem~\cite{vonNeumann, Hall2013, meraUniquenessLandauLevels2024}, we may write $|u_0 ^\alpha \rangle = \sum_{\mathrm{m} = 0} ^{\infty} \sum_{\mathrm{j}} c^{\alpha} _{\mathrm{m}, \mathrm{j}} |\mathrm{m}, \mathrm{j} \rangle$ with $\{| \mathrm{m} \rangle \}$ an infinite harmonic-oscillator/cyclotron basis on which the magnetic translations act, and $\{|\mathrm{j}\rangle\}$ a basis of internal degrees of freedom, ``blind'' to the magnetic translations.
This is a (possibly infinite) Landau-level multiplet with additional internal degrees of freedom, concluding the proof. 
\hfill $\square$

As for the form factors, we find
\begin{gather}
    \begin{aligned}
        \lambda^{\alpha \gamma} _{\boldsymbol{q}} 
         & = \sum_{\mathrm{m}_1, \mathrm{m}_2} \sum_{\mathrm{j}} \left(c^\alpha _{\mathrm{m}_1 ,\mathrm{j}}\right)^* c^\gamma _{\mathrm{m}_2 ,\mathrm{j}} \langle \mathrm{m}_1 |t_{-\boldsymbol{q}}| \mathrm{m}_2 \rangle,
    \end{aligned}
\end{gather}
namely, linear superpositions of LL form factors.
This is a multiplet generalization of the $\mathrm{SU}\left(N\right)$-extended GMP algebra~\cite{Ezawa:2003prb, moonSpontaneousInterlayerCoherence1995}.
We note that if only one cyclotron level $|\mathrm{m}\rangle$ exists in the multiplet, band orthonormality implies $\sum_{\mathrm{j}} \left(c^\gamma _{\mathrm{m} ,\mathrm{j}}\right)^* c^\alpha _{\mathrm{m} ,\mathrm{j}} = \delta^{\alpha \gamma}$, and the algebra closes strictly, with $n \mid C_{\text{tot}}$.

\emph{Conclusions.} We considered two notions of closure for projected-density commutation algebras in multiband systems: strict closure (Eq.~\eqref{eq: closed algebra}, Theorem~\ref{th: multiband WS}) and element-wise closure (Eq.~\eqref{eq: element-wise algebra}, Theorem~\ref{th: element-wise}). 
Theorems~\ref{th: multiband WS} and~\ref{th: element-wise} impose strong restrictions on such algebras. In particular, strict closure is necessarily GMP, extending the Wang-Simon theorem. Element-wise closure must be GMP within each band, strongly resembles it in the inter-band terms, and generalizes its $\mathrm{SU}\left(N\right)$-extension~\cite{Ezawa:2003prb}.

The irreducible, translation-compatible representations of GMP algebras were found to be unique and have coprime $C_{\text{tot}}$ and $n$ (Theorem~\ref{th: irreps}). Realizations of the GMP algebra in multiband systems depend on the nature of the irrep.  If it is one-dimensional, the density operator decomposes
into single bands each satisfying the GMP algebra independently. This ``trivial'' realization is available if and only if $ n \mid C_{\text{tot}}$.
A construction of a higher-dimensional irrep ($n \nmid C_{\text{tot}}$) in the form of a folded Landau level is given shortly. Before proceeding, we note that $|C_{\text{tot}}| > 1$ representations can be decomposed if the requirement of invariance under lattice translations is dropped. This can be done by mapping a band onto color-entangled LLs~\cite{wuBlochModelWave2013, barkeshliTopologicalNematicStates2012a, wangOriginModelFractional2023} and considering a single color.

Consider a lattice system under a commensurate magnetic field $B$. Let $A_{\text{uc}}$ be the unit-cell area and $A_{\Phi}\defeq \Phi_0 / B$ the area per flux quantum ($\Phi_0$), and suppose
$A_{\text{uc}} / A_{\Phi} = p/q$ with $p$ and $q$ coprime integers. For a tight-binding model, this is the setting of the celebrated Hofstadter problem~\cite{hofstadterEnergyLevelsWave1976}. Here we consider the continuum. For $q = 1 < p$, each LL forms $p$ bands per magnetic BZ with $|C_{\text{tot}}| = 1$; we refer to such an LL as a folded LL~\cite{sarkarLatticeInducedSplittingConnectivity2026}. In the limit of negligible periodic modulation, it maintains its flatness, quantum-geometric uniformity and is a GMP irrep.
Inherently multiband FCIs have been identified in folded-LL-like systems~\cite{sarkarUnconventionalFractionalPhases2025b}. 
Our work shows that they too possess a GMP limit~\cite{TightBinding}. 
Whether GMP mimicry indeed correlates with multiband FCI stability is left for future work.

Finally, we note that the applications of closed commutation algebras go beyond FCI stabilization.
For instance, calculating the excitation energy in the single-mode approximation in flat bands generally requires computing four-point density correlators. Yet, two-point correlators suffice with the GMP algebra~\cite{girvinMagnetorotonTheoryCollective1986, macdonaldCollectiveExcitationsFractional1986} and three-point ones in the presence of a moir\'e
potential~\cite{paulShiningLightCollective2025, kousaTheoryMagnetorotonBands2025a}. This carries over to element-wise closure, with band-resolved correlators.

\emph{Acknowledgments.}
The author is grateful to Ziwei Wang for insightful comments on an earlier version of this manuscript.
This research was supported by the Israel Science Foundation (ISF Grant No. 1914/24), the ISF Quantum Science and Technology program (Grant No. 2478/24), the Deutsche Forschungsgemeinschaft (DFG, CRC/TRR 183, Project No. 277101999, Project C02) and the Minerva Foundation. P.E. acknowledges personal support from the Chaim Mida Prize and the CHE/PBC fellowship for Outstanding Doctorate students in Quantum Science and Technology.

\emph{AI Use Disclosure.}
Claude Opus 5.5 (Anthropic) was used to prove Theorems~\ref{th: multiband WS},~\ref{th: irreps} and~\ref{th: element-wise}.
The author verified each step and assumes full responsibility for the content.

\bibliography{references, comments}

\begin{thebibliography}{60}
\bibitem [{Red()}]{ReducibilityDecomposability}%
  \BibitemOpen
  \bibinfo {note} {Any decomposable representation is reducible. The converse also holds since $\bar{\rho}_{\boldsymbol{q}} ^\dagger = \bar{\rho}_{-\boldsymbol{q}}$ (the density operators form a *-algebra). Let $\mathcal{H}$ be a Hilbert space and $\mathcal{W} \subset \mathcal{H}$ a nontrivial subspace, invariant under all density operators. Let $x \in \mathcal{W}$ and $y \in \mathcal{W}^\perp$. $\langle \bar{\rho}_{\boldsymbol{q}} y, x\rangle = \langle y, \bar{\rho}_{-\boldsymbol{q}} x\rangle = 0$, since $\bar{\rho}_{-\boldsymbol{q}} x \in \mathcal{W}$. Hence, $\bar{\rho}_{\boldsymbol{q}} y \in \mathcal{W}^\perp$ for any $y \in \mathcal{W}^\perp$ so $\mathcal{W}^\perp$ is invariant under density operators. A similar proof holds for lattice translations. Finally, $\mathcal{H} = \mathcal{W} \oplus \mathcal{W}^\perp$, i.e., $\mathcal{H}$ is decomposable.}\BibitemShut {Stop}%
\bibitem [{not()}]{noteZeroBerryCurvature}%
  \BibitemOpen
  \bibinfo {note} {Claim (2) of Theorem~\ref{th: multiband WS} requires $\Omega \neq 0$. Consider, for instance, the subspace spanned by $\{|u^1 _{\boldsymbol{k}} \rangle, |u^2 _{\boldsymbol{k}} \rangle \}$ where $|u_{\boldsymbol{k}}^1 \rangle = \begin{pmatrix} \cos\left(k_x\right) & \sin\left(k_x\right) & 0 & 0 \end{pmatrix}$ and $|u_{\boldsymbol{k}}^2 \rangle = \begin{pmatrix} 0 & 0 & \cos\left(2k_x\right) & \sin\left(2k_x\right) \end{pmatrix}$. The algebra closes with $s \equiv 0$ and it is straightforward to verify that the non-Abelian Berry curvature is identically zero. However, $\mathcal{G}_{xx} \left(\boldsymbol{k}\right) = \text{diag}\left(1, 4\right) \not\propto \mathbb{1}_2$.}\BibitemShut {Stop}%
\end{thebibliography}

\section*{End Matter}

\begin{lemma}[Properties of $\mathcal{V}$ subspaces]
    \label{lemma: V subspaces}
    Let $v$ be a common eigenvector of $S_1, S_2 ^{n'}$ and let $\mathcal{V}$ be a subspace as in Eq.~\eqref{eq: V subspace}. Then,
    \begin{enumerate}[label=\arabic*)]
        \item $\mathcal{V}$ is invariant under $S_1, S_2$.
        \item $\textnormal{dim} \mathcal{V} = n'$.
    \end{enumerate}
\end{lemma}

\emph{Proof.}
Let the $S_1, S_2 ^{n'}$ eigenvalues of $v$ be $S_1 v = e^{i\phi}v$ and $S_2 ^{n'} v = e^{i\varphi} v$,
with $\phi, \varphi \in \mathbb{R}$ due to the unitarity of $S_{1,2}$. Using Eq.~\eqref{eq: S12 commutation relations}, we find
\begin{gather}
    \label{eq: S12 actions}
    \begin{aligned}
        S_1 \cdot S_2 ^j v & = e^{2\pi i \frac{C_{\text{tot}}'}{n'} j} S_2 ^j S_1 v
        = e^{2\pi i \frac{C_{\text{tot}}'}{n'} j + i\phi} S_2 ^j v \in \mathcal{V},
        \\ S_2 \cdot S_2 ^j v & = S_2 ^{j+1} v = e^{i \varphi \delta_{j, n' - 1}} S_2 ^{{\left(j+1\right) \bmod n'}}v \in \mathcal{V},
    \end{aligned}
\end{gather}
for any $0 \le j < n'$, so $S_{1,2} \mathcal{V} = \mathcal{V}$.
\hfill $\square_1$

By construction, $\text{dim} \mathcal{V} \le n'$. By Eq.~\eqref{eq: S12 actions} and the coprimality of $C_{\text{tot}}'$ and $n'$, basis vectors $S_2 ^j v$ have distinct $S_1$ eigenvalues. Since $S_1$ is unitary, the set $\{S_2 ^j v \}_{0\le j < n'}$ is orthogonal, so $\text{dim} \mathcal{V} \ge n'$.
\hfill $\square$

\begin{lemma}[Uniqueness of GMP representations]
    \label{lemma: uniqeness}
    Let $\bar{\rho} _{\boldsymbol{q}} ^{(1,2)}$ be density operators on $n_{1,2}$ bands with nonzero Berry curvatures $\Omega_{1,2}$ and form factor functions $f_{1,2}$ satisfying the same GMP algebra. Then,
    \begin{enumerate}[label=\arabic*)]
        \item $\Omega_1 = \Omega_2$.
        \item If, in addition, $\bar{\rho} _{\boldsymbol{q}} ^{(1)}$ and $\bar{\rho} _{\boldsymbol{q}} ^{(2)}$ are irreps, they are unitarily equivalent up to a lattice-momentum shift.
    \end{enumerate}
\end{lemma}

\emph{Proof.} Since both satisfy the same GMP algebra, the structure constants are the same, namely,
\begin{gather}
    \begin{aligned}
        & \sin\left(\frac{\Omega_1}{2} \boldsymbol{q}_1 \wedge \boldsymbol{q}_2\right)
        \frac{f_1 \left(\boldsymbol{q}_1\right) f_1 \left(\boldsymbol{q}_2\right)}{f_1 \left(\boldsymbol{q}_1 + \boldsymbol{q}_2\right)}
        \\ & \quad = \sin\left(\frac{\Omega_2}{2} \boldsymbol{q}_1 \wedge \boldsymbol{q}_2\right)
        \frac{f_2 \left(\boldsymbol{q}_1\right) f_2 \left(\boldsymbol{q}_2\right)}{f_2 \left(\boldsymbol{q}_1 + \boldsymbol{q}_2\right)}.
    \end{aligned}
\end{gather}
Take both $\boldsymbol{q}_1$ and $\boldsymbol{q}_2$ to be small. Recalling $f_{1,2}\left(0\right) = 1$, we obtain $\Omega_1 = \Omega_2$ by comparing $\mathcal{O}\left(q^2\right)$ terms.
\hfill $\square_1$

Let $\eta\left(\boldsymbol{q}\right) \defeq \ln \left(f_1 \left(\boldsymbol{q}\right) / f_2 \left(\boldsymbol{q}\right)\right)$.
Structure constant equality implies $\eta$ obeys the Cauchy equation $
\eta\left(\boldsymbol{q}_1\right) + \eta\left(\boldsymbol{q}_2\right) = \eta\left(\boldsymbol{q}_1 + \boldsymbol{q}_2\right) 
$, whose only continuous solution is $\eta\left(\boldsymbol{q}\right) = i \boldsymbol{y} \cdot \boldsymbol{q}$~\cite{wangClosedBandProjectedDensity2025, Kuczma2009}, namely, $f_1 \left(\boldsymbol{q}\right) = e^{i \boldsymbol{y} \cdot \boldsymbol{q}} f_2 \left(\boldsymbol{q}\right)$. The $\boldsymbol{y}$ coefficients are real since $f_{1,2} ^* \left(\boldsymbol{q}\right) = f_{1,2} \left(-\boldsymbol{q}\right)$~\cite{wangClosedBandProjectedDensity2025}. 
Claim~(1) implies $C_{\text{tot};1}/n_1 = C_{\text{tot};2}/n_2$. Since both are irreps, $C_{\text{tot};1,2}$ and $n_{1,2}$ are coprime, so $n_1 = n_2 \defeq n$. Let us work in the gauge of Eq.~\eqref{eq: gauge choice} for each system. Applying Eq.~\eqref{eq: abelian gauge form factors} we get
$\Lambda_{\boldsymbol{q}}^{(1)} \left(\boldsymbol{k}\right) = e^{i \boldsymbol{y} \cdot \boldsymbol{q}}\Lambda_{\boldsymbol{q}}^{(2)} \left(\boldsymbol{k}\right)$, and the phase can be removed by a scalar gauge transformation.

To conclude the proof, we need to show the sewing matrices are equivalent. Let us modify the $\mathcal{V}$ basis (Eq.~\eqref{eq: V subspace}) by $S_2 ^{j} v \to e^{-i\varphi j / n} S_2^j v$. Eq.~\eqref{eq: S12 actions} of Lemma \ref{lemma: V subspaces} implies $S_{1,2}$ take universal forms up to phases in this basis,
\begin{gather}
    \begin{aligned}
        S_1 ^{(1,2)} & = e^{i \phi^{(1,2)}} \text{diag}_{j=0,\dots,n-1} \left(e^{2\pi i \frac{C_{\text{tot}}}{n} j}\right);
        \\ S_2 ^{(1,2)} & = e^{i \varphi ^{(1,2)} / n} \cdot \text{cyclic shift},
    \end{aligned}
\end{gather}
where only $\phi$ and $\varphi$ distinguish systems (1) and (2). A unitary $\mathcal{V}^{(1)} \to \mathcal{V}^{(2)}$ map is $\boldsymbol{k}$-independent and preserves $\Lambda_{\boldsymbol{q}} \propto \mathbb{1}_n$.
The phases can be fixed by a lattice-momentum shift $\boldsymbol{\kappa}$.
Let us relabel $|\alpha, \boldsymbol{k} \rangle' = p_{\boldsymbol{k}, \boldsymbol{\kappa}} |\alpha, \boldsymbol{k} + \boldsymbol{\kappa}\rangle$. Acting with $\bar{\rho}_{\boldsymbol{q}}$ and matching the results on the original and new bases, we find $p_{\boldsymbol{k}, \boldsymbol{\kappa}} = e^{-i\left(\Omega/2\right) \boldsymbol{\kappa} \wedge \boldsymbol{k}}$.
Similarly,
\begin{gather}
    \begin{aligned}
        |\alpha, \boldsymbol{k} + \boldsymbol{g} \rangle ' 
        & = \frac{p_{\boldsymbol{k}+ \boldsymbol{g}, \boldsymbol{\kappa}}}{p_{\boldsymbol{k}, \boldsymbol{\kappa}}}
        \sum_{\beta} S^{\alpha \beta} \left(\boldsymbol{k} + \boldsymbol{\kappa}, \boldsymbol{g}\right) | \beta, \boldsymbol{k} \rangle '
        \\ & = e^{-i\Omega \boldsymbol{\kappa} \wedge \boldsymbol{g}}
        \cdot e^{-i \frac{\Omega}{2} \boldsymbol{k} \wedge \boldsymbol{g}}\sum_{\beta} S_0 ^{\alpha \beta} \left(\boldsymbol{g}\right) | \beta, \boldsymbol{k} \rangle ',
    \end{aligned}
\end{gather}
so $S_{1,2} ' = e^{-i\Omega \boldsymbol{\kappa} \wedge \boldsymbol{g}_{1,2}}S_{1,2}$. 
To show equivalence up to a lattice-momentum shift, 
it suffices to find $\boldsymbol{\kappa}$ such that
\begin{gather}
    \begin{aligned}
        \Omega \boldsymbol{\kappa} \wedge \boldsymbol{g}_1 & = \phi ^{(1)} - \phi^{(2)}
        \quad\quad \quad\bmod 2\pi,
        \\ \Omega \boldsymbol{\kappa} \wedge \boldsymbol{g}_2 & = \frac{1}{n}\left(\varphi ^{(1)} - \varphi^{(2)}\right)
        \quad\!\!\bmod 2\pi.
    \end{aligned}
\end{gather}
There is a solution since $\Omega \neq 0$ and $\boldsymbol{g}_1 \not \parallel \boldsymbol{g}_2$.
\hfill $\square_2$

\begin{lemma}[$\chi \equiv 1$ gauge]
    \label{lemma: chi1}
    There is a gauge where $\chi$ (Eq.~\eqref{eq: element-wise form factors}) is identically $1$.
\end{lemma}
\emph{Proof.}
Having found that $\Omega_\alpha = \Omega_\gamma$ for any two bands within the same block,
Eq.~\eqref{eq: chi condition} implies $\ln \chi ^{\alpha \gamma}$ obeys the Cauchy equation $\ln \chi^{\alpha \gamma} \left(\boldsymbol{k}\right) + \ln \chi^{\alpha \gamma} \left(\boldsymbol{q}_2\right) = \ln \chi^{\alpha \gamma} \left(\boldsymbol{k} + \boldsymbol{q}_2\right)$. Its only continuous solutions are linear~\cite{wangClosedBandProjectedDensity2025, Kuczma2009}, and thus $\chi ^{\alpha \gamma} = \exp\left(i\boldsymbol{x}^{\alpha \gamma} \cdot \boldsymbol{k}\right)$. The bound $|\Lambda| \le 1$ implies $\boldsymbol{x}$ are real, conjugation implies $\boldsymbol{x}^{\alpha \beta} = -\boldsymbol{x}^{\beta \alpha}$, 
and Eq.~\eqref{eq: multiplication condition} implies $\boldsymbol{x}^{\alpha \gamma} = \boldsymbol{x}^{\alpha \beta} + \boldsymbol{x}^{\beta \gamma}$, for any $\alpha, \beta$ and $\gamma$. Thus, defining $\boldsymbol{b}^\alpha \defeq \frac{1}{n}\sum_{\beta} \boldsymbol{x}^{\alpha \beta}$, we find $\boldsymbol{x}^{\alpha \gamma} = \boldsymbol{b}^\alpha - \boldsymbol{b}^{\gamma}$. With the gauge transformation $|u^\alpha _{\boldsymbol{k}} \rangle \to \exp\left(i\boldsymbol{b}^\alpha \cdot \boldsymbol{k}\right) |u^\alpha _{\boldsymbol{k}} \rangle$, we obtain $\chi \equiv 1$.
\hfill $\square$

\end{document}